\documentclass[conference]{IEEEtran}
\IEEEoverridecommandlockouts

\renewcommand{\baselinestretch}{0.94}

\usepackage{cite}
\usepackage{amsmath,amssymb,amsfonts}
\usepackage{algorithmic}
\usepackage{graphicx}
\usepackage{textcomp}
\usepackage{xcolor}
\usepackage{booktabs}
\usepackage{subcaption}
\usepackage[normalem]{ulem}
\def\BibTeX{{\rm B\kern-.05em{\sc i\kern-.025em b}\kern-.08em
    T\kern-.1667em\lower.7ex\hbox{E}\kern-.125emX}}

\usepackage[hidelinks]{hyperref}
\usepackage{amsthm}
\usepackage[small,full]{complexity}
\usepackage[ruled,linesnumbered]{algorithm2e}
\usepackage{stfloats}
\usepackage{multirow}
\usepackage{fontawesome5}

\theoremstyle{definition} \newtheorem{problem_formal}{Problem}
\newtheorem{algo_formal}{Algorithm}
 \newcommand{\twodots}{\mathinner {\ldotp \ldotp}}

\begin{document}

\title{A Novel Framework for Decentralized \\ Hybrid Federated and Split Learning}

\author{\IEEEauthorblockN{Mohammed Elbamby, Fionn {Mc~Inerney}, Dimitra Tsigkari}
\IEEEauthorblockA{Telef\'onica Scientific Research, Barcelona, Spain\thanks{All of the authors contributed equally to this work, which was funded by the European Union’s Horizon programme under Grant Agreement No 101135982 (HYPER-AI), the Smart Networks and Services Joint Undertaking (SNS JU) under the European Union’s Horizon Europe and innovation programme under Grant Agreement No 101139067 (ELASTIC), and the Horizon MSCA Postdoctoral Fellowship under Grant Agreement 101210495 (OPALS). Views and opinions expressed are however those of the authors only and do not necessarily reflect those of the European Union. Neither the European Union nor the granting authority can be held responsible for them.
\begin{center} \includegraphics[width=2.87cm,trim={0cm 0.53cm 0cm 0cm},clip]{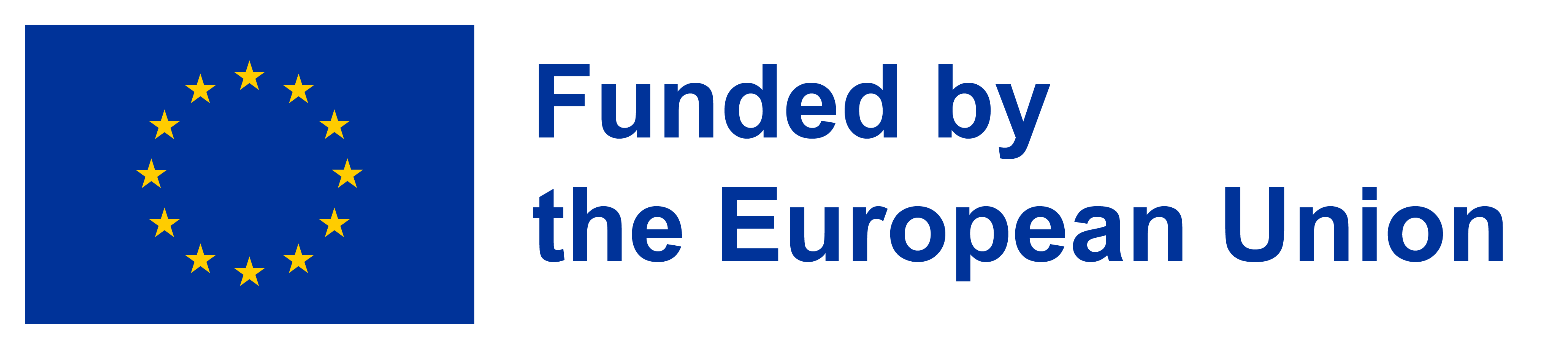}
\end{center}
}
}
}

\maketitle

\begin{abstract}
Split Learning~(SL) is a distributed learning framework where a deep learning model is split into parts, and devices (clients) may offload the processing task of a part to a helper, i.e., a computationally-powerful device. This allows clients with limited capabilities to participate in the training. When clients’ resources are highly heterogeneous, hybrid federated and split learning~(HFSL) supports both modes, i.e., Federated Learning~(FL) or SL, while all models and model parts are aggregated in each round. In decentralized environments, i.e., in the absence of central entities such as helpers or an aggregator, several resource allocation challenges arise in HFSL. Specifically, given the network topology and available resources of the different devices, one needs to decide on the client-helper assignment and communication relays needed for aggregation. We propose a novel framework for decentralized HFSL that addresses these challenges. In particular, we formulate these problems and solve them using polynomial-time approximation algorithms. Our numerical evaluations of these algorithms across diverse network topologies and parameters reveal a near-optimal performance (at most $9\%$ suboptimality) and a clear improvement over baselines.
\end{abstract}

\section{Introduction}
Split Learning (SL) is a distributed learning paradigm that allows devices with limited resources to collaboratively train a deep learning~(DL) model~\cite{vepakomma2018split, thapa2022splitfed}. In SL, the model is split into 2 or more parts (e.g., consisting of consecutive layers in the case of convolutional neural network models) and devices offload some of these parts to a more powerful device, known as a helper, which may be a server at the cloud or the network edge. Among the different variants of SL in the literature, SplitFedv1~\cite{thapa2022splitfed} is one of the most prominent ones, and the focus of this paper. In this variant, all model parts are aggregated by the aggregator leading to a model accuracy that is the same as the one of Federated Learning~(FL)~\cite{thapa2022splitfed}.

Both SL and FL assume the presence of central entities such as helpers or an aggregator. However, in decentralized environments, with device-to-device~(D2D) communications and in the absence of central entities, the roles of helpers and aggregator might be shared among several devices or be passed from one device to another as the training progresses. When combined with highly heterogeneous resources (i.e., memory and computation capacity), the hybrid approach, between SL and FL, is the natural choice. Specifically, some devices may participate through SL and others through FL while possibly acting as helpers and aggregators. Hybrid federated and split learning~(HFSL) has been studied in the presence of central entities, with a focus on training time~\cite{li2024accelerating, TTIC25} and energy efficiency\cite{liu2022energy}. Related works on SL or HFSL with D2D communications focus on training time and model accuracy~\cite{shen2023effectively, cheng2023cheese, chang2025d2d} in the presence of a central aggregator.

\begin{figure}[!t]
\centering
\includegraphics[width=0.97\columnwidth, trim={3.3cm 8.7cm 12.7cm 3.6cm},clip]{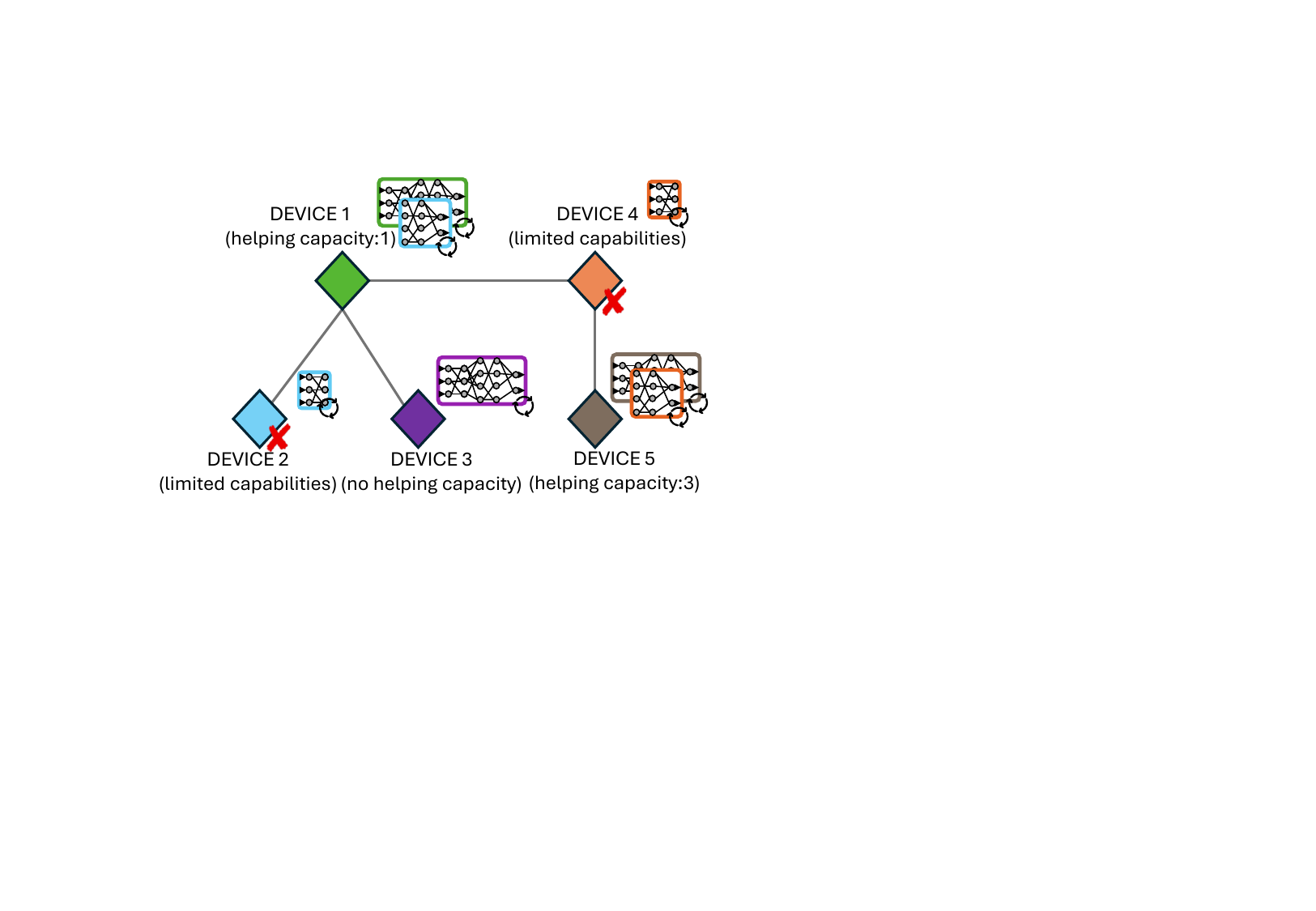}
\caption{HFSL in a decentralized scenario. Devices marked with  a red ``X'' cannot train the entire model locally. The other devices can train the entire model locally and may also possibly act as helpers for their neighbors.}\label{fig:intro}
\end{figure}

Decentralized HFSL poses several resource allocation challenges. In particular, in a decentralized setting, given a network topology and heterogeneous resources~(as depicted in Fig.~\ref{fig:intro}), the following fundamental questions  arise: 1) how to decide on the client-helper assignment, and 2) how to perform the model aggregation?
While the first question may seem similar to the one studied in fog computing~\cite{pu2016d2d, tu2020network} or SL~\cite{tirana2024workflow, ganian2026makespan}, decentralized HFSL requires a more generic approach where some devices may not be able to participate  in the training. In fact, a given network may not have enough resources to train the  DL model. Further, the second question differs from the ones studied in decentralized FL~\cite{pappas2021ipls, beltran2023decentralized} since the roles of the different network nodes (helper or client) need to be taken into account. Answering the aforementioned questions is the first step towards a swarm intelligence under resource heterogeneity, but also towards an SL
that is more robust against device failures.

We propose a novel framework for decentralized HFSL and provide efficient algorithms that address its fundamental aspects, with a focus on resource allocation. For the client-helper assignment, we consider a generic setting where each device with limited capabilities is characterized by a utility and a load (Sec.~\ref{sec:setup}). Moreover, for the aggregation, our problem formulation and proposed solution take into account the role of each device in the training and its position in the network. Our contributions can be summarized as follows:

$\bullet$ We formulate the problem of deciding the client-helper assignment as a utility maximization problem and show that it is equivalent to the {\sc Multiple Knapsack with Assignment Restrictions} problem, to which we apply a 1/2-approximation algorithm (Sec.~\ref{subsec:assign}).

$\bullet$ For the model aggregation, we formulate the problem of minimizing the number of clients acting as relay nodes. We show that this is equivalent to the
{\sc Steiner Tree with Minimum Number of Steiner Points} problem, to which we apply a $(\ln\Delta+5)$-approximation algorithm, where $\Delta$ is the maximum degree of the network (Sec.~\ref{subsec:aggregation}). 

$\bullet$ Through extensive numerical evaluations, we show that the aforementioned algorithms achieve near-optimal performances and improve on baselines. Experiments with different network topologies and problem parameters showcase the efficiency and scalability of the algorithms (Sec.~\ref{sec:evaluation}).

\section{Problem Setup}\label{sec:setup}

Let $V$ be the set of all devices that communicate through a connected graph\footnote{This graph may be derived based on either  the proximity of devices (in the case of wireless connectivity) or  an overlay network where possibly some edges are missing because they do not satisfy delay-related thresholds.} $G=(V,E)$ with the aim to collaboratively train a DL model.
Devices' resources are heterogeneous: some devices do not have enough memory or computing capabilities to train the model~(e.g., IoT devices) and others have capabilities to train locally the model~(as in~FL) and possibly help some of the neighboring devices with their training workload~(through the SL paradigm), i.e., acting as helpers. Let $H \subseteq V$ 
be the set of devices that fall into the latter case, and $C:= V\setminus H$ the set of devices that need a helper~(we call these devices \emph{SL clients}).  Each device $h$ in $H$ is characterized by a \emph{helping capacity}, denoted by  $c(h)\in \mathbb{N}$, which may be determined by its memory capacity, energy budget (e.g., renewable energy), or constraints on the communication channels. Devices in $H$ with a helping capacity of zero participate in the training through FL, but cannot assist neighboring SL clients, and so, are called \emph{FL~clients}. The rest of the devices in $H$ are referred to as \emph{helpers}.

The training task of each SL client  can be shared with a helper by splitting the DL model into two or more parts according to their capabilities. 
Given the splitting of the model~(that is done prior to the training), each SL client $i \in C$ is characterized by a \emph{load} $\ell(i)\in \mathbb{Z^+}$ that captures the compute, memory, or energy resource demand of this SL client's task. We assume that this load will be passed on to a single helper and that it does not exceed the helping capacity of its adjacent helpers. 
Moreover, every SL client  $i \in C$ is also characterized by the \emph{utility} $p(i)\in \mathbb{Z^+}$ that this SL client brings if it participates in the training. This  may capture, for example, the device's position in the graph $G$: device 4 in Fig.~\ref{fig:intro} is the connecting node between two helpers (i.e., it is a cut vertex), and therefore, its utility could be set to be high since this device will necessarily need to participate in the aggregation as a relay node. 
Alternatively, the utility may depend on the SL client's data profile in scenarios of high data heterogeneity or the SL client's priority in the training.

We assume that, prior to the training, a computationally-powerful device (e.g., a helper) is nominated to act as the orchestrator of the training, as in related work on DFL~\cite{beltran2023decentralized}. The orchestrator discovers the graph $G$ through standard methods/protocols and may perform a client selection prior to the client-helper assignment phase. Thus, we assume that~$G$ consists of selected clients.
The optimization problems formulated in Sec.~\ref{sec:methodology} are solved at the orchestrator for it to coordinate the training.
The role of orchestrator may be passed to another device later on, and changes in the network that alter the client-helper assignment can be addressed at the end of a training round (due to the SL workflow~\cite{TTIC25}).

\section{Problem Formulation and Methodology}
\label{sec:methodology}

\subsection{Phase 1: Client-Helper Assignment}
\label{subsec:assign}

\begin{figure}[!t]
\centering
\includegraphics[width=0.87\columnwidth, trim={2.8cm 5.55cm 7cm 5.06cm},clip]{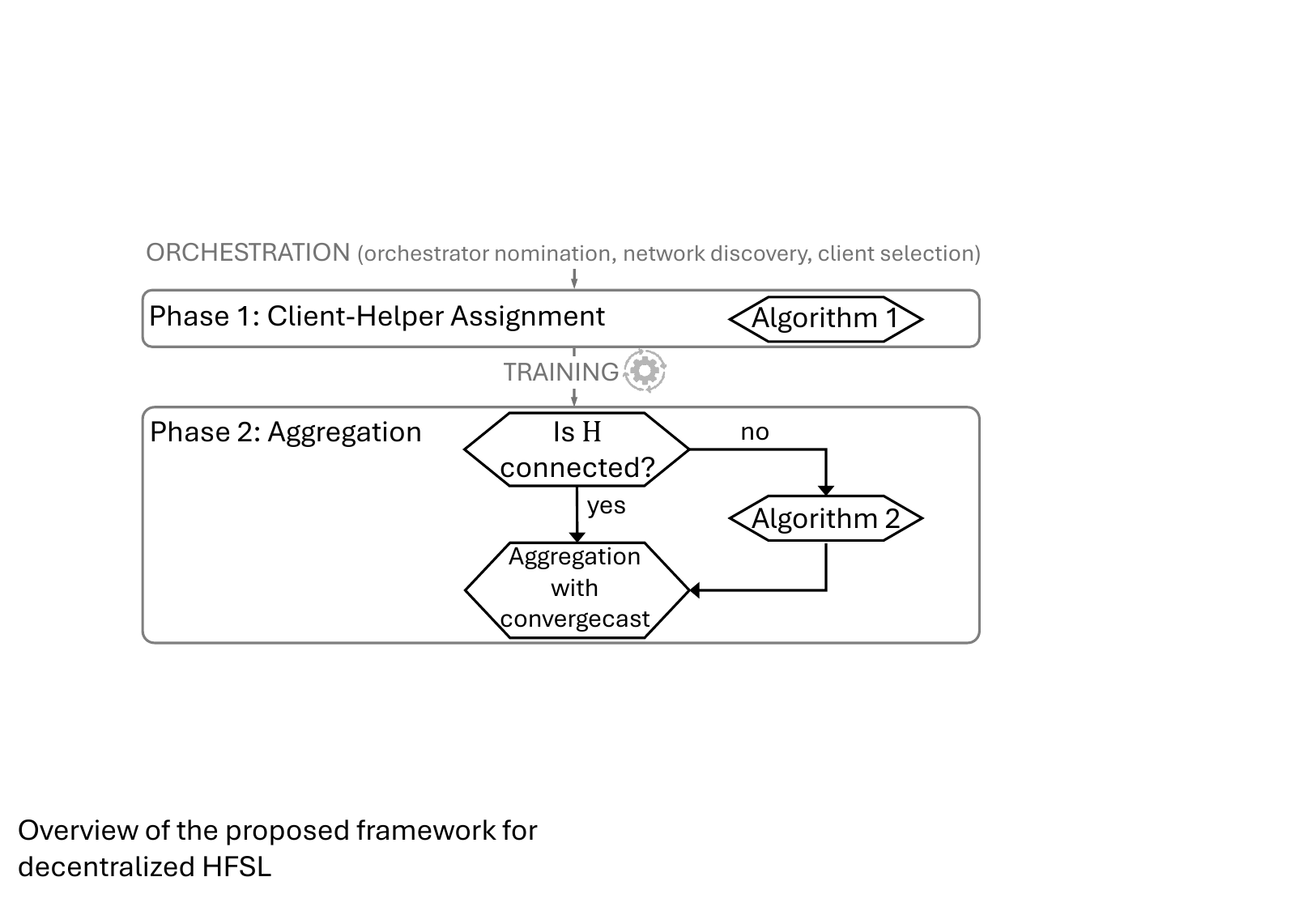}
\caption{The proposed framework for decentralized HFSL.}\label{fig:flowchart}
\end{figure}

The proposed framework is depicted in Fig.~\ref{fig:flowchart}. 
We first formulate the problem of deciding the client-helper assignment in decentralized HFSL. We stress that it may be impossible to assign each SL client to a helper without exceeding any of the helpers' capacities. This is in contrast to the settings of fog computing and SL~\cite{pu2016d2d, tu2020network,tirana2024workflow, ganian2026makespan}, where, typically, the goal is  to assign all tasks or clients to central computing entities. 
Tailored to decentralized HFSL, we aim to maximize the total utility of the SL clients assigned to helpers. If each SL client's utility is $1$, this is equivalent to maximizing the number of participating SL clients.\footnote{If it is impossible to assign each SL client to a helper, the orchestrator~may accept the returned assignment or redo the client selection. Future~work could study the interplay between client selection and client-helper assignments.}
We observe that the problem is equivalent to the {\sc Multiple Knapsack with Assignment Restrictions} ({\sc MKAR}) problem (see, e.g.,~\cite{Nutov2006}), where the SL clients are the items, the helpers are the knapsacks, and an SL client can only be assigned to a helper adjacent to them in~$G$. Defining the decision variables $x_{ij}$ to be $1$ if SL client~$i$ is assigned to helper~$j$, and $0$ otherwise, the problem can be formulated as an integer linear program: 

\begin{problem_formal}[{\sc MKAR} problem]
\begin{IEEEeqnarray}{rclll} 
     	  & {\text{maximize  }} &  \sum_{i\in C}\sum_{j\in H}p(i)x_{ij} &&\nonumber \IEEEeqnarraynumspace \\ 
            &\text{s.t.  }& \sum_{i\in C}\ell(i)x_{ij}\leq c(j)~\forall j\in H, \label{eq:MKAR_capacity}
            \IEEEeqnarraynumspace  \\
            && x_{ij}=0~\forall i\in C,~\forall j\in H \text{ s.t. } ij\notin E, \label{eq:MKAR_connect}\IEEEeqnarraynumspace  \\
  &&  x_{ij}\in \{0,1\},\label{eq:prob1_x_binary}\IEEEeqnarraynumspace 
  \end{IEEEeqnarray}
\end{problem_formal}

\noindent where the constraints in~\eqref{eq:MKAR_capacity} ensure that the helpers' capacities are respected, and the constraints in~\eqref{eq:MKAR_connect} ensure that each SL client can only be assigned to a neighboring helper.

The {\sc MKAR} problem is strongly \NP-hard~\cite{GareyJ79} and also \APX-hard~\cite{Nutov2006}, i.e., it does not admit a Polynomial-Time Approximation Scheme (PTAS) unless $\P=\NP$. Despite this, the problem admits a polynomial-time (1/2)-approximation algorithm~\cite{Nutov2006}, which we apply to solve it.

\begin{algo_formal}[{\sc NBY} Algorithm~\cite{Nutov2006}] \textbf{1)} It  transforms the {\sc MKAR} instance into an instance of the {\sc Maximum Cost Flow} ({\sc MCF}) problem as illustrated in Fig.~\ref{fig:example}(a-b), where two vertices $s$ and $t$ are added and the aim is to compute the maximum cost flow from $s$ to $t$ that adheres to the edge capacity constraints. \textbf{2)} It solves the {\sc MCF} problem (e.g., using the network simplex algorithm~\cite{BJS11}) from which a client-helper assignment can be extracted (corresponding to the flows from SL clients to helpers) that is, however, non-feasible, as the load of some SL clients may be distributed across multiple helpers.
\textbf{3)} It then performs a rounding of the solution after which the edges corresponding to the partial assignments from SL clients to helpers form a forest, where each tree of the forest has at most one SL client that is a leaf. \textbf{4)} It then computes a maximum matching of this forest and, for each such edge, assigns the full load of the SL client to the helper. 
\textbf{5)} The resulting assignment guarantees that each SL client is assigned to at most one helper, and, for each helper, there is at least one SL client whose removal ensures that the capacity of the helper is not exceeded. For each helper, the algorithm either removes one such SL client or the minimum number of SL clients in ascending order of utility (whichever yields higher utility), to make the assignment feasible.
\end{algo_formal}

 Algorithm~1 runs in $T(|C|,|H|)+O(|C|^2|H|^2)$ time, where $T(|C|,|H|)$ is the time to compute a maximum cost (s,t)-flow in a capacitated bipartite graph with parts of size $|C|$~and~$|H|$, which can be as low as $|A|^{1+o(1)}$~\cite{CKLPGS22} in digraphs with $|A|$~arcs. However, we implement it with the network simplex algorithm~\cite{BJS11}, which is often faster in practice.  

\subsection{Phase 2: Aggregation}
\label{subsec:aggregation}

\begin{figure}[!t]
    \centering    \includegraphics[width=0.71\linewidth]{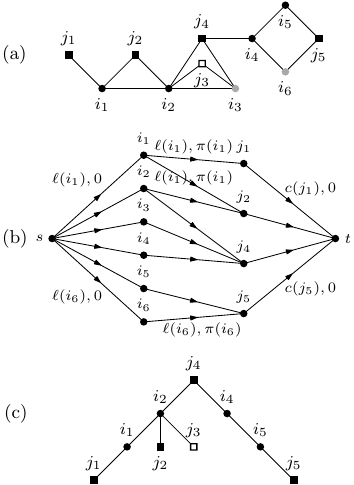}
    \caption{(a) Example graph $G$ where filled and unfilled squares represent helpers and FL clients, respectively. Circles represent SL clients and black ones are chosen as relay nodes by Alg.~2 in Phase~2 with $i_2$ and $i_1$ chosen in that order in the first step, and $i_4$ and $i_5$ chosen in the second step. (b)~{\sc MCF} instance generated from $G$ in Alg.~1 in Phase~1.~Each edge has label $(\text{capacity},\text{cost})$ and $\pi(i)=p(i)/\ell(i)$ for all~$i$. (c)~Convergecast tree of depth $3$ for aggregation in Phase~2.}
    \label{fig:example}
\end{figure}

The orchestrator coordinates the training using the client-helper assignment obtained by Algorithm~1. At the end of each training round (that may consist of multiple batches and local epochs), all model parts must be aggregated, e.g., through \texttt{FedAvg}.
We propose a method to perform the aggregation that minimizes the number of SL clients acting as relay nodes. In contrast to related work, e.g.,~\cite{pappas2021ipls}, we do not consider the case of asynchronous aggregation.

All SL clients participating in the training need to share their local model parts with their assigned helper, who will then aggregate these (together with their own model) into a single weighted aggregated model, e.g., through \texttt{FedAvg}. The weight will correspond to how many different models were aggregated so that the final aggregation will be the same as the one in FL when all clients share their local model with a single aggregator. Then, the aggregation needs to continue gathering the weighted models until a single device can do the final aggregation, which means that the helpers and FL clients need to form a \emph{connected subgraph}. If they do not form a connected subgraph, then some SL clients (that may be participating in the training or not) will be required to act as relay nodes so that the subgraph of devices performing the aggregation after the initial step is connected. However, since SL clients are low-resource devices, it is important to minimize the number of them that will be needed to perform aggregation in this process. This problem is different from related work~\cite{fotouhi2024dominating} that solves the connected dominating set problem for the aggregation. In particular, they do not minimize the number of resource-constrained devices that act as relay nodes in the aggregation, and do not describe the aggregation beyond each client sending their updates to their neighbor in the dominating set. Whereas, we also address the latter through the convergecast method, as discussed below. 

First, we aim at selecting a subset $R\subseteq C$ of minimum size such that the subgraph induced by the vertices in $H\cup R$ is connected. To achieve this, we solve the {\sc Steiner Tree with Minimum Number of Steiner Points} ({\sc STMNSP}) problem (see, e.g.,~\cite{Guha1999}) where~$H$ is the set of terminals. To formally define this problem, we ensure the connectivity constraint using the classic method of flows by letting $h\in H$ and creating a directed graph $G'=(V,A)$ from $G$ by making each edge $ij\in E$ bidirectional, and defining $f_{ij}$ and $f_{ji}$ to be the amount of flow on the arc $ij$ ($ji$, respectively). We define the decision variable $x_v$ to be $1$ if the vertex $v\in V$ is selected, and $0$ otherwise. Finally, there is a decision variable $e_{ij}$ for all $ij\in A$ that equals $1$ if both $x_i$ and $x_j$ equal $1$, and $0$ otherwise (constraints (\ref{eq:e1}-\ref{eq:e3}) and \eqref{eq:e4} below ensure this). The problem can now be formulated as an integer linear program: 

\begin{problem_formal}[{\sc STMNSP} problem]
\begin{IEEEeqnarray}{rclll} 
     	  & {\text{minimize  }} &  \sum_{v\in V}x_v &&\nonumber  \\ 
            &\text{s.t.  }&  x_v=1~\forall v\in H, \label{eq:helper} \\ && e_{ij}\leq x_i~\forall ij\in A, \label{eq:e1} \\ && e_{ij}\leq x_j~\forall ij\in A, \label{eq:e2} \\ && e_{ij}\geq x_i+x_j-1~\forall ij\in A, \label{eq:e3} \\ && \sum_{i:hi\in A} f_{hi}-\sum_{i:ih\in A} f_{ih}=\sum_{v\in V}x_v-1,
            \label{eq:flow1} \\ && \sum_{j:ij\in A} f_{ij}-\sum_{j:ji\in A} f_{ji}=-x_i~\forall i\in V\setminus \{h\}, \label{eq:flow2} \\ && f_{ij}\leq (\sum_{v\in V}x_v-1)e_{ij}~\forall ij\in A, \label{eq:flow3} \\ && f_{ij}\geq 0~\forall ij\in A, \label{eq:flow4} \\ &&  e_{ij}\in \{0,1\} \text{ and }  x_v\in \{0,1\}, \label{eq:e4} 
  \end{IEEEeqnarray}
\end{problem_formal}

\noindent where the constraints in~\eqref{eq:helper} ensure that helpers and FL clients are selected (act as terminals), and the constraints in (\ref{eq:flow1}-\ref{eq:flow4}) guarantee that the subgraph induced by the vertices in the set $\{v\mid x_v=1, v\in V\}$ is connected. Specifically, \eqref{eq:flow1} and \eqref{eq:flow2} ensure that the device $h\in H$ sends a unit of flow to every other vertex in $\{v\mid x_v=1, v\in V\}$, and \eqref{eq:flow3} sets the capacity of edges to the max flow if they are in the subgraph induced by the vertices in $\{v\mid x_v=1, v\in V\}$, and to $0$ otherwise.

The {\sc STMNSP} problem is \NP-hard as it generalizes the {\sc Steiner Tree} problem~\cite{GareyJ79}, and it is as hard to approximate as the {\sc Set Cover} problem~\cite{KleinR95}. However, it admits a polynomial-time $(\ln\Delta+5)$-approximation algorithm~\cite{Guha1999}, where $\Delta$ is the maximum degree of $G$,  which we apply to solve it. Note that this approximation factor depends on the approximation factor of the algorithm for the {\sc Steiner Tree} problem that will be used as a subroutine. For the subroutine, we use the polynomial-time $2$-approximation algorithm of~\cite{Mehlhorn1988}, and thus, describe Algorithm~2 under this assumption.

\begin{algo_formal}[{\sc GK} Algorithm~\cite{Guha1999}]
It starts with $R=\emptyset$ and, for each group of terminals that induces a connected subgraph, those terminals are merged. While the subgraph induced by $H\cup R$ is not connected and there is a vertex in $V\setminus (H\cup R)$ that merges at least two terminals, it selects the vertex that merges the largest number of terminals. For example, in Fig.~\ref{fig:example}(a), $i_2$ is selected first as it merges three such terminals, and then $i_1$ next as it merges two. Once this step can no longer be performed, if the subgraph induced by $H\cup R$ is still not connected, then the algorithm applies the 2-approximation algorithm of~\cite{Mehlhorn1988} for the {\sc Steiner Tree} problem with the current set of merged terminals and each edge having unit weight, and adds the vertices incident to the chosen edges in the solution to $R$. For example, in Fig.~\ref{fig:example}(a), $i_4$ and $i_5$ are added to $R$ in this step. 
\end{algo_formal} 

Algorithm~2 runs in $O(|V||E|+|V|^2\log{|V|})$ time, and the algorithm of~\cite{Mehlhorn1988} runs in $O(|E|+|V|\log{|V|})$ time.

Finally, given the connected subgraph induced by the vertices in $H\cup R$, we apply the classic \emph{convergecast method}~\cite{Peleg00} to perform the aggregation. In order to maximize parallelization in this step, we find a center (i.e., a vertex for which the maximum distance from it to any other vertex is minimized) of the connected subgraph induced by the vertices in $H\cup R$ using, e.g., the Floyd-Warshall algorithm which runs in $O(V^3)$ time~\cite{CLRS}. This center will be the final aggregator as this minimizes the depth of the convergecast tree for the aggregation. In detail, from this center, we perform a Breadth-First Search (BFS) in the connected subgraph, which generates the convergecast tree to perform the aggregation. From the bottom up to the root of the tree (i.e., the center of the subgraph), in parallel, the children send their weighted aggregated model to their parent in the tree and the parent aggregates the models (including its own) before sending it on to their parent, until the root performs the final aggregation. For example, Fig.~\ref{fig:example}(c) shows the convergecast tree generated from the connected subgraph in Fig.~\ref{fig:example}(a) with $j_4$ as the root.

\section{Performance Evaluation}
\label{sec:evaluation}

We evaluate Algorithms~1~and~2 of the proposed framework on graphs of varying size~$n \in \{50, 100, \ldots, 1000\}$, where $n:=|V|$. For each graph size, we generate multiple random instances and report average metrics with standard-error bands. As commonly done in related work, e.g.,~\cite{tu2020network, lera2018availability}, we consider three topology families: Barab\'asi-Albert~(BA) graphs with attachment parameter $m{=}6$, Watts-Strogatz~(WS) graphs with $k{=}8$ and rewiring probability $p{=}0.3$, and random trees, while we also perform sensitivity analyses on these parameters. Moreover, we consider these topologies since the BA and WS graphs are random graphs that emulate real-world networks, with the former having the scale-free property and the latter exhibiting small-world properties, while trees are included due to them being the sparsest connected graphs. In every instance, $20\%$ of the nodes are designated as helpers unless stated otherwise, and $10\%$ as FL clients. We consider a capacity-constrained setting  in which the total helper capacity covers $80\%$ of the total SL client load. SL client loads and utilities are drawn uniformly at random from the intervals $\{1\twodots3\}$ and $\{1\twodots5\}$, respectively, and helper capacities are set proportionally to the expected neighborhood size.
We use Python~3.12 to implement Algorithms~1 and~2, NetworkX~3.6.1 to generate the graphs, and PuLP~3.3.0 with the CBC solver to obtain the optimal ILP solutions, all of which are run on an off-the-shelf laptop with an Apple M3 Pro CPU with 11 cores and 18 GB of RAM running macOS~26.

\noindent \textbf{Metrics \& Baselines.} Our main interest is the optimality and running time of Algorithms 1 and 2. Metrics like accuracy are out of the scope of this work as they depend on the client selection (which, we recall, may be performed prior to Phase~1), whereas our algorithms focus on the resource-allocation aspects of the training. We compare Algorithms~1~and~2 against the optimal solution, as well as the following baselines (the first two are for Phase~1 and the last two are for Phase~2):
\begin{itemize}
    \item \textbf{Utility Greedy:} sorts SL clients by decreasing utility. Each SL client is assigned to the first neighboring helper that has enough remaining capacity.
    \item \textbf{Density Greedy:} sorts SL clients by decreasing utility-to-load ratio. Each SL client is assigned to the first neighboring helper that has enough remaining capacity.
     \item \textbf{Mehlhorn~\cite{Mehlhorn1988}:} a 2-approximation algorithm for the {\sc Steiner Tree} problem (see Algorithm~2 description).
    \item \textbf{Shortest-Path Tree (SPT):} a shortest-path tree from a center of $G$ that spans $H$. This minimizes the depth of the convergecast tree.
\end{itemize}

\begin{figure*}[!t]
\centering

\begin{subfigure}[t]{0.32\textwidth}
    \centering
    \includegraphics[width=\linewidth]{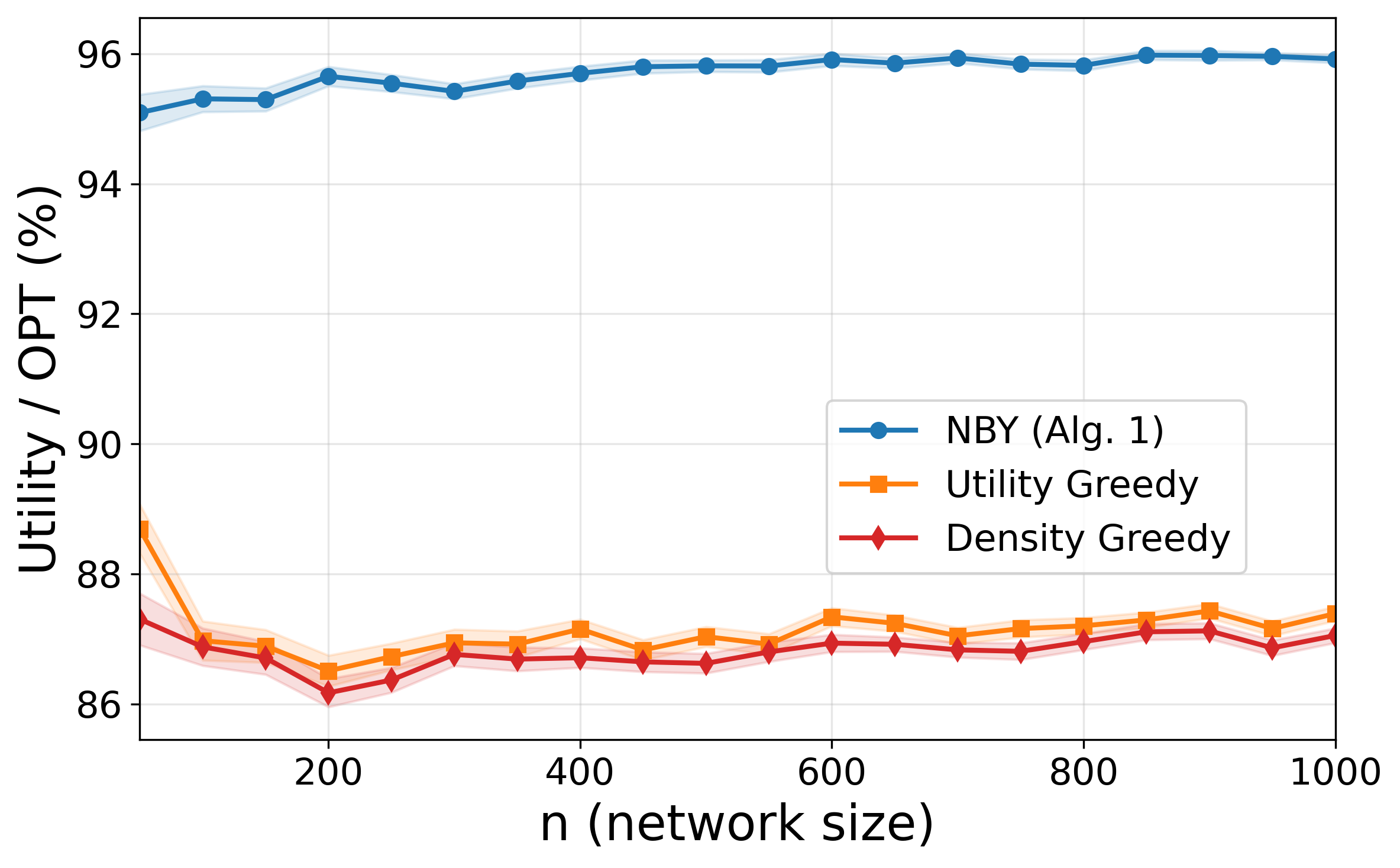}
    \caption{Phase 1: BA}
\end{subfigure}
\hfill
\begin{subfigure}[t]{0.32\textwidth}
    \centering
    \includegraphics[width=\linewidth]{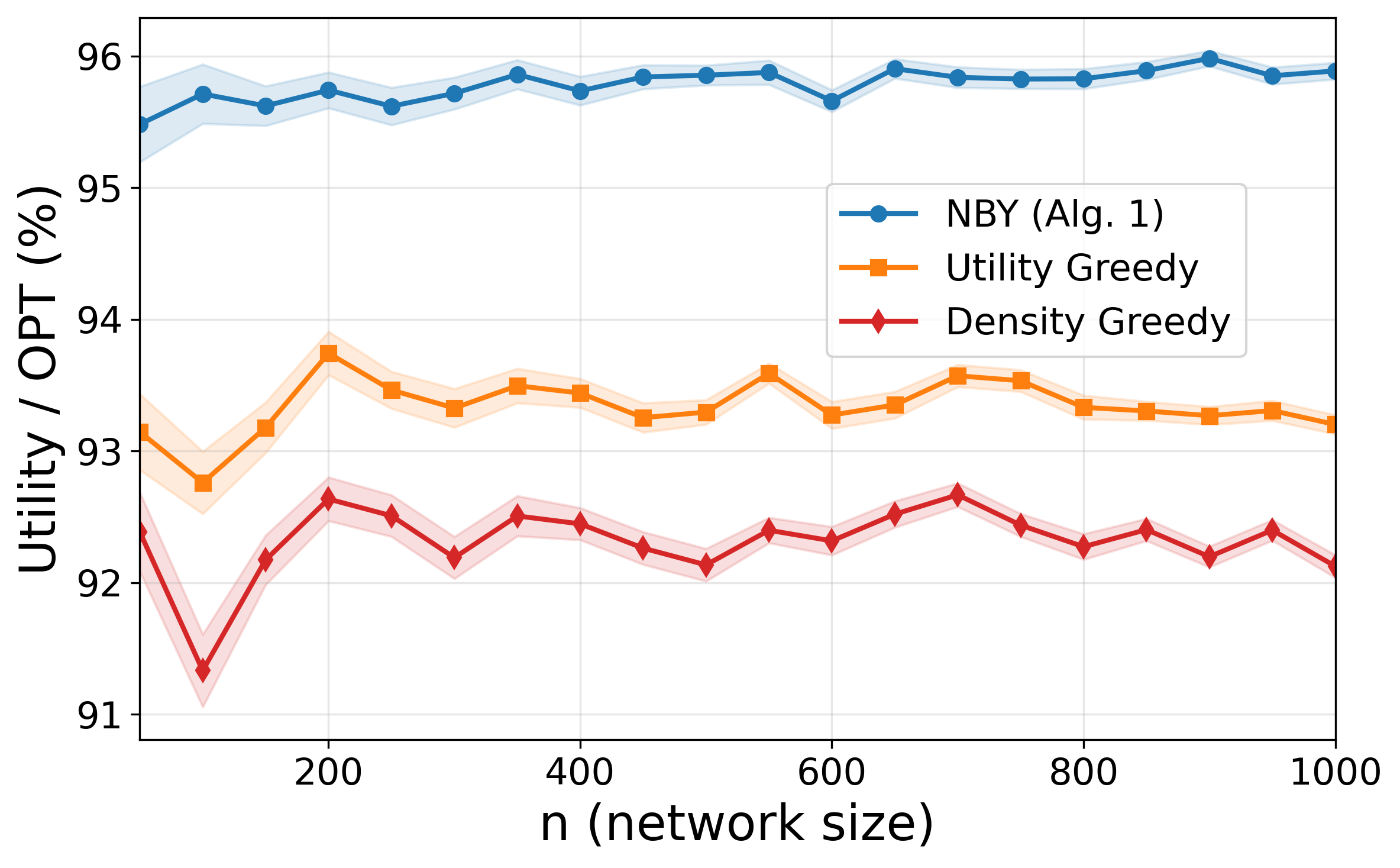}
    \caption{Phase 1: WS}
\end{subfigure}
\hfill
\begin{subfigure}[t]{0.32\textwidth}
    \centering
    \includegraphics[width=\linewidth]{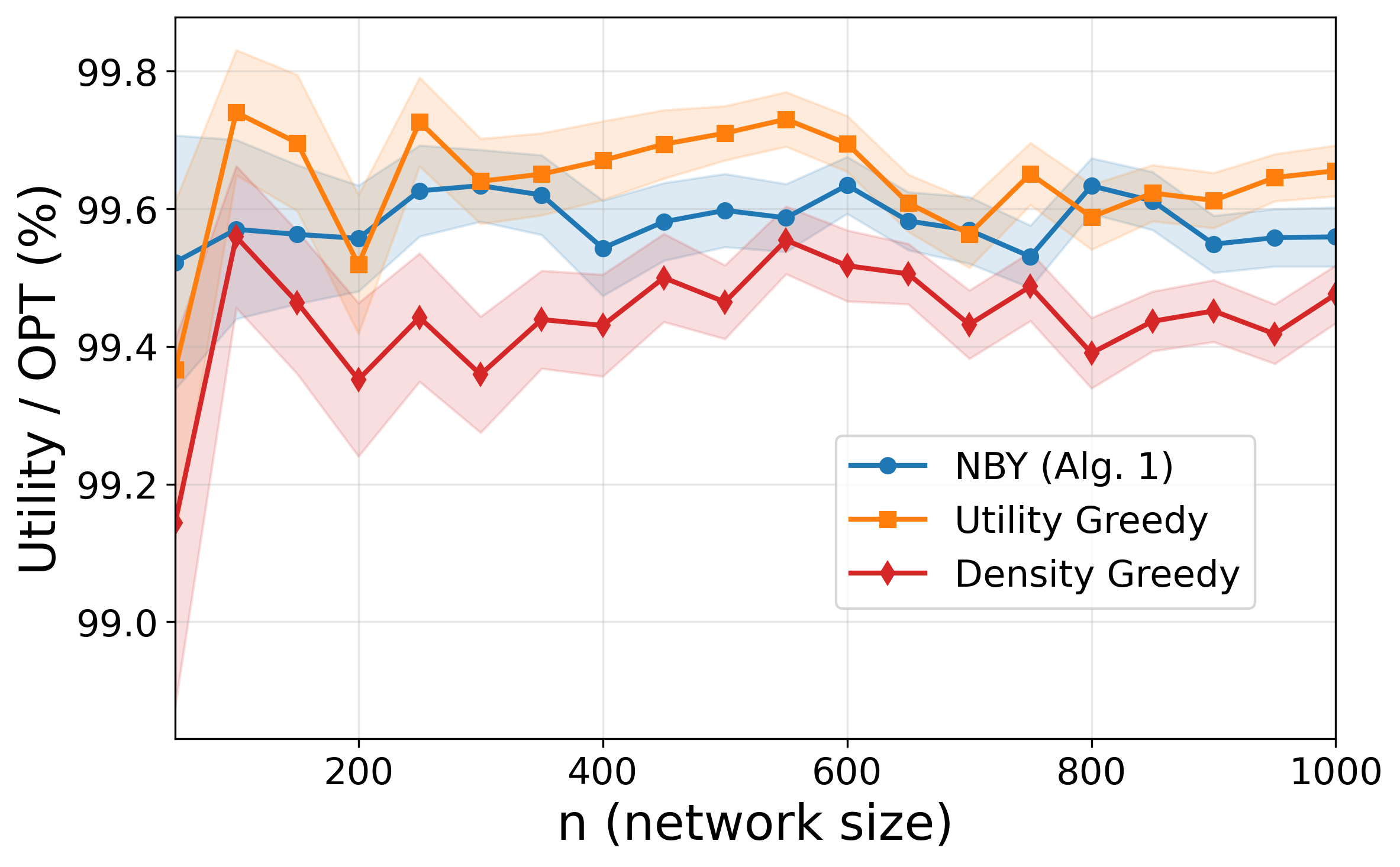}
    \caption{Phase 1: Tree}
\end{subfigure}

\vspace{0.6em}

\begin{subfigure}[t]{0.32\textwidth}
    \centering
    \includegraphics[width=\linewidth]{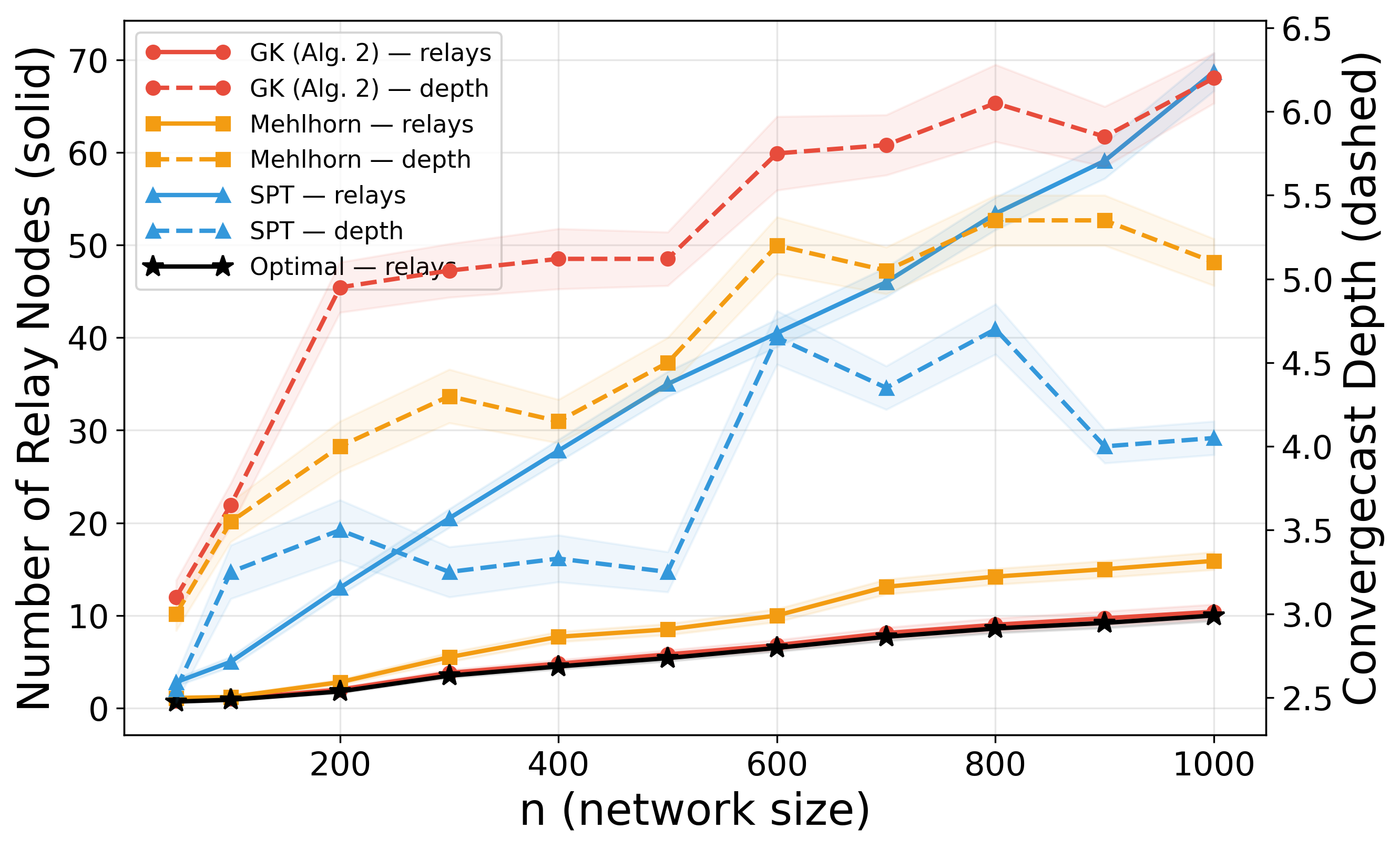}
    \caption{Phase 2: BA}
\end{subfigure}
\hfill
\begin{subfigure}[t]{0.32\textwidth}
    \centering
    \includegraphics[width=\linewidth]{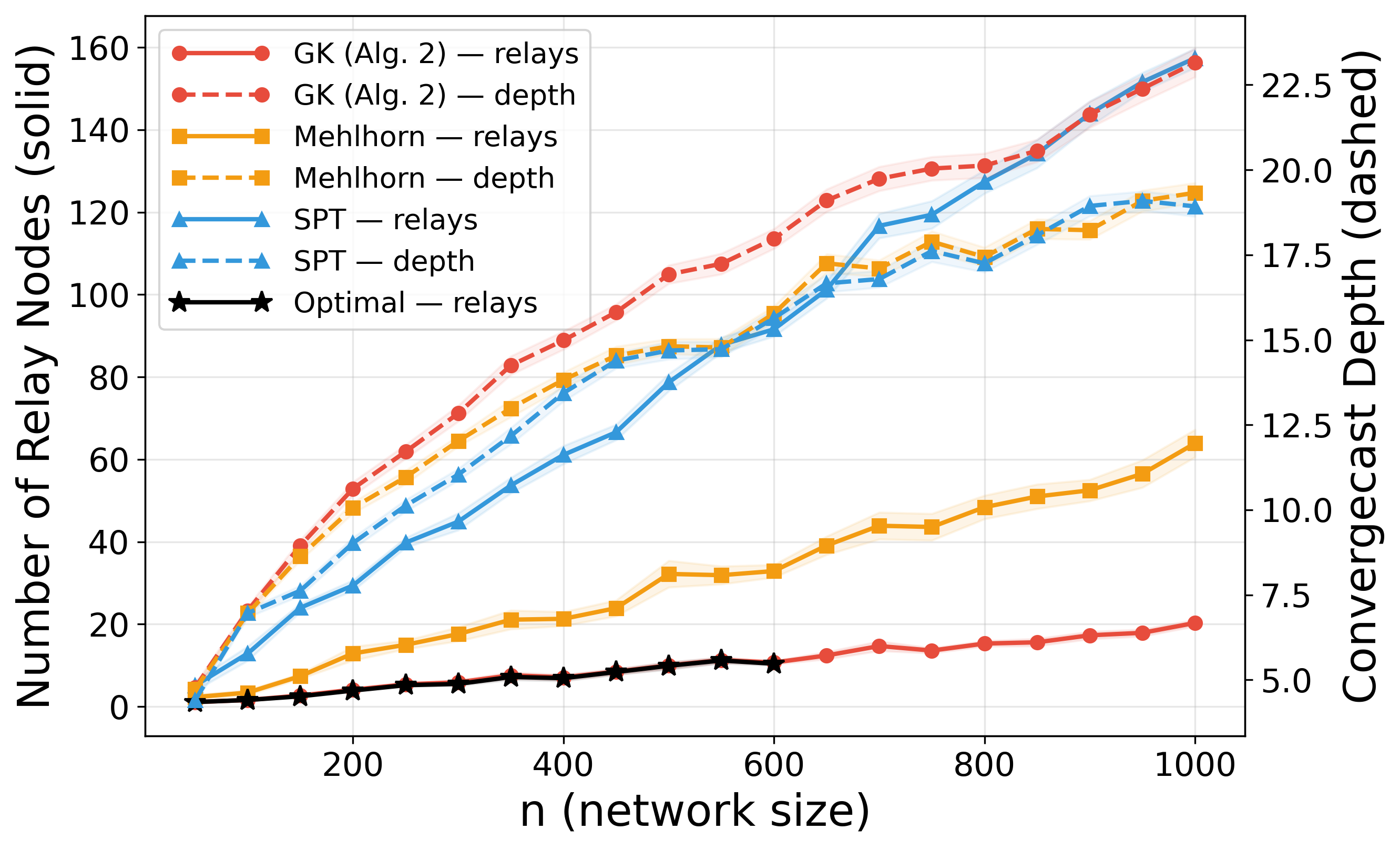}
    \caption{Phase 2: WS}
\end{subfigure}
\hfill
\begin{subfigure}[t]{0.32\textwidth}
    \centering
    \includegraphics[width=\linewidth]{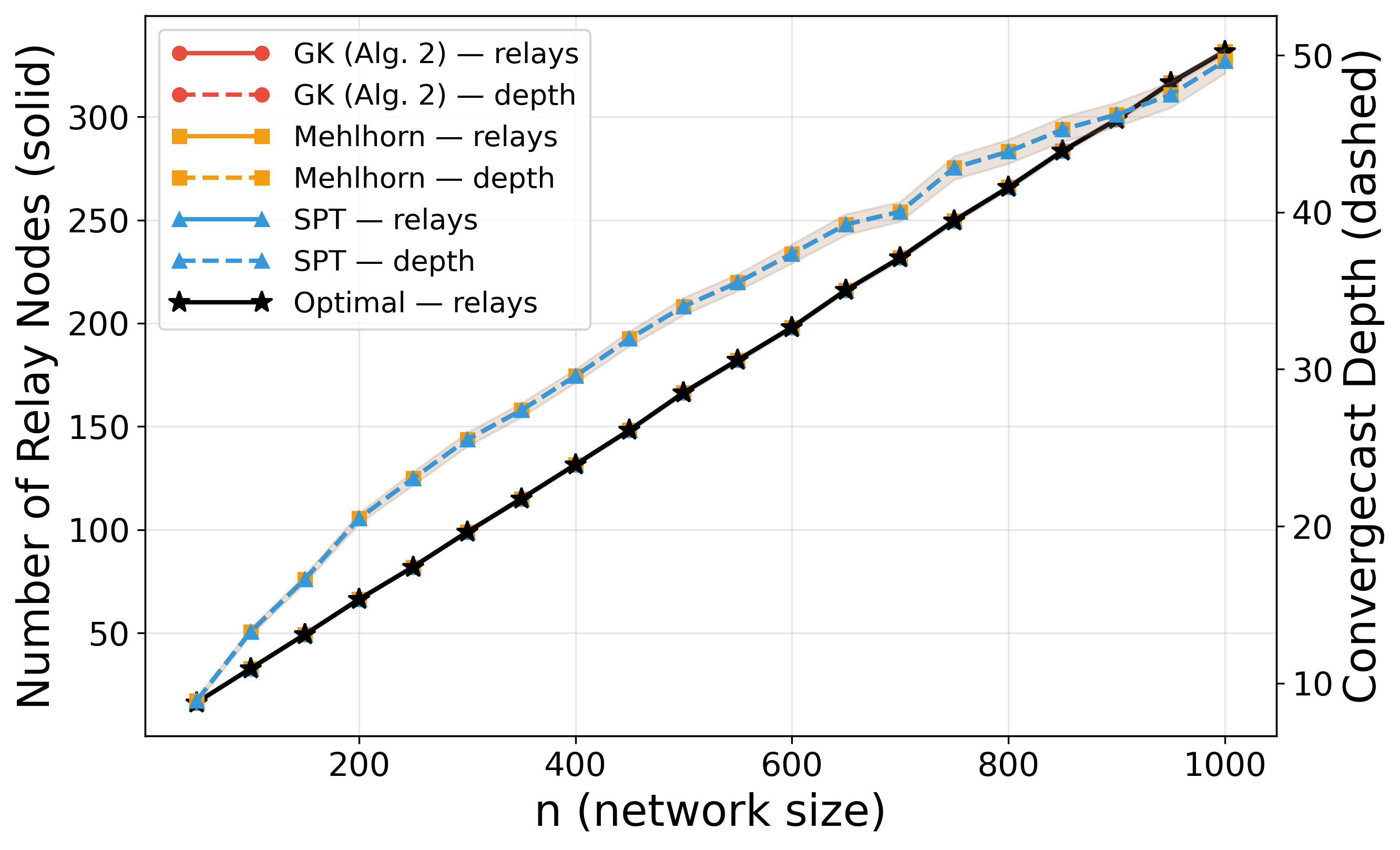}
    \caption{Phase 2: Tree}
\end{subfigure}

\caption{Phase~1 and Phase~2 results across BA, WS, and tree topologies.}
\label{fig:stage12-panel}
\end{figure*}

\noindent \textbf{Results for Phase~1.} 
Fig.~\ref{fig:stage12-panel}(a)-(c) show the utility achieved by each algorithm as a percentage of the optimal. On BA graphs, Algorithm 1 achieves 95--96\% of the optimal value across all network sizes, and is 6--9\% above the greedy baselines. On WS graphs, the performance gains are 2--4\% above the baselines. These gains are due to Algorithm~1 making global decisions, whereas the baselines make local decisions. On trees, all algorithms perform very close to the optimal. This is due to random trees having an average degree around~2, which means that most SL clients have at most one adjacent helper, which results in the algorithms behaving similarly.

\noindent \textbf{Results for Phase~2.}  
Fig.~\ref{fig:stage12-panel}(d)-(f) report the number of relay nodes and the depth of the convergecast tree. On both BA and WS graphs, Algorithm~2 uses significantly fewer relay nodes than the baselines and almost the same number as the optimal. Also, Mehlhorn's algorithm performs better than SPT. We point out that the optimal values in Fig.~\ref{fig:stage12-panel}(e) are shown only for a subset of the network sizes since higher values were computationally prohibitive to solve with an ILP.
On the other hand, the results show that Algorithm~2 produces convergecast trees of greater depth than both the Mehlhorn and SPT algorithms. This is expected, as fewer relay nodes result in fewer options for the root of the convergecast tree, as well as possibly longer paths in the connected subgraph.
Finally, on trees, all three algorithms converge to the same relay counts and convergecast tree depths, since, by the definition of a tree, there is a unique path between any pair of terminals.

\begin{figure}[!t]
\centering
\includegraphics[width=0.91\columnwidth]{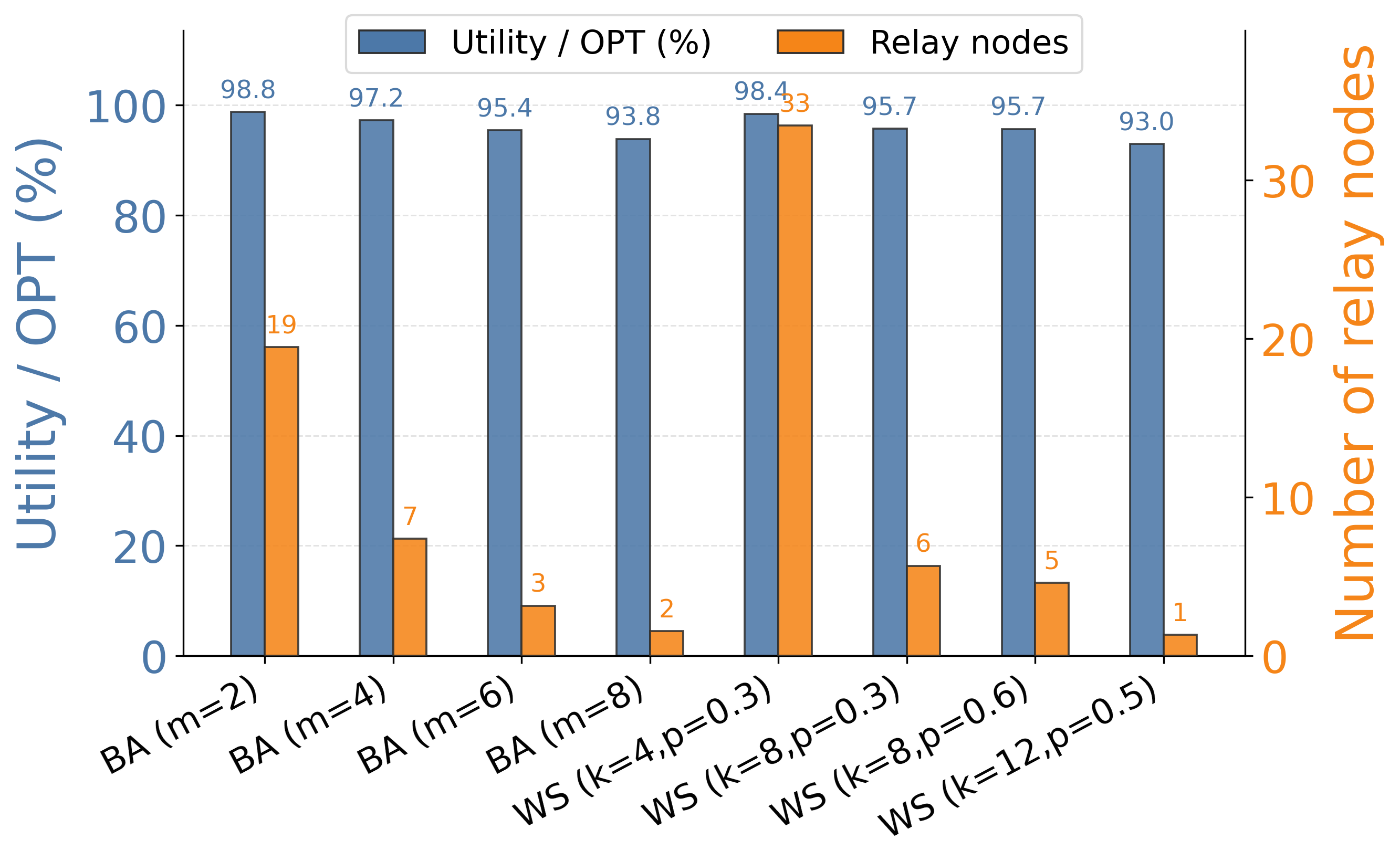}
\caption{Results for Algorithms 1 and 2 for different parameters of BA and WS graphs when $n=300$.}
\label{fig:exp3}
\end{figure}

\noindent \textbf{Sensitivity Analysis w.r.t.~Graph Parameters.}
Fig.~\ref{fig:exp3} investigates the impact of the parameters of BA and WS graphs on the performance of Algorithm~1~(against the optimal) and Algorithm~2 when $n{=}300$. It shows that less dense graphs (BA $m{=}2$, WS $k{=}4$) yield higher utility gain, but require many relay nodes. Conversely, in graphs with higher density (BA $m{=}8$, WS $k{=}12$), the performance of Algorithm~1 drops slightly, but the helpers are well-connected, which results in very few relay nodes. This reveals a fundamental tradeoff in decentralized HFSL environments, in which denser graphs make finding a near-optimal client-helper assignment more challenging, but simplify the aggregation process.

\begin{figure}[!t]
\centering
\includegraphics[width=0.831\columnwidth]{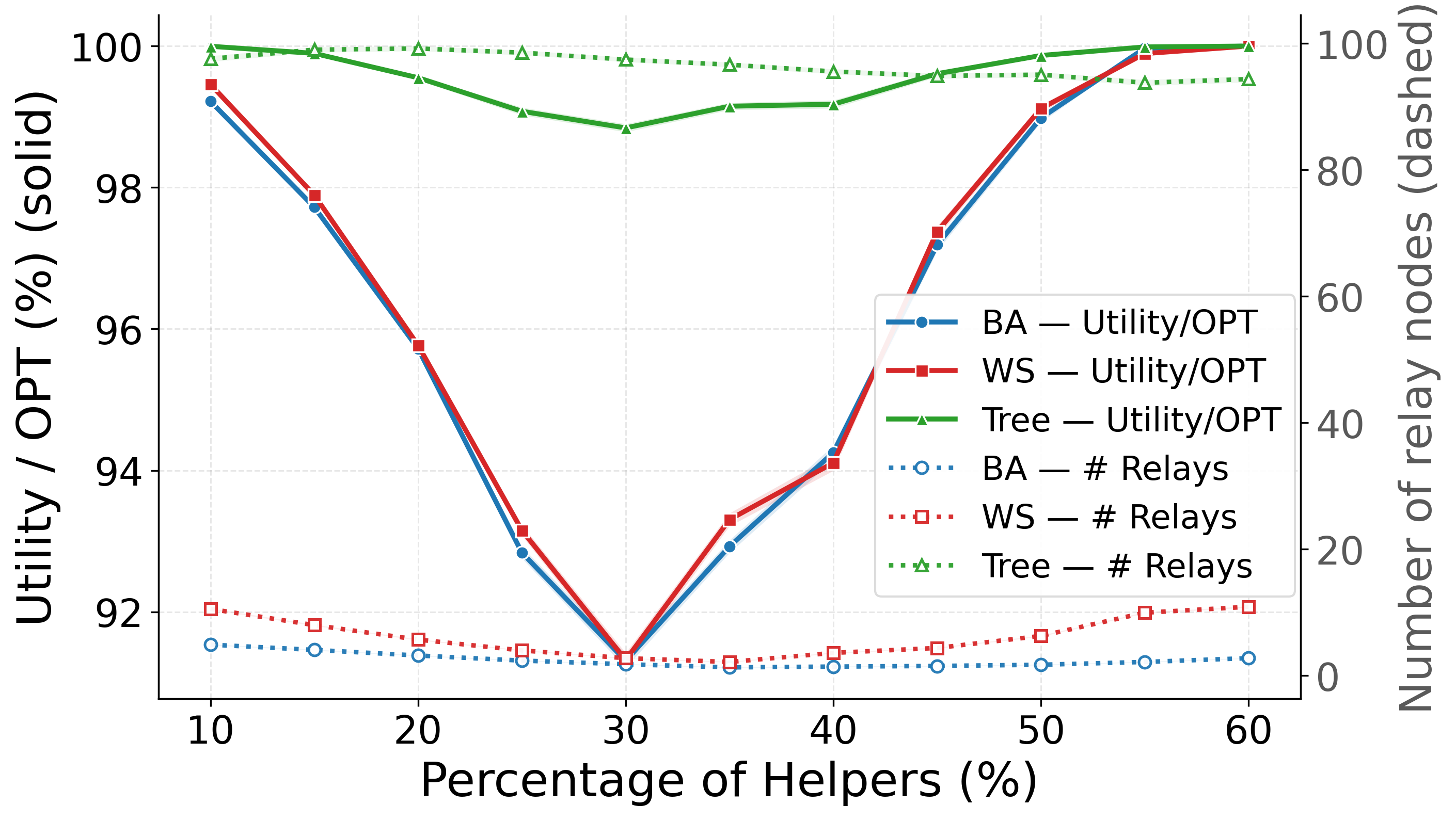}
\caption{Results for Algorithms~1~and~2 for different percentages of nodes that are helpers when $n=300$.}
\label{fig:exp4}
\end{figure}

\noindent \textbf{Sensitivity Analysis w.r.t.~the Number of Helpers.}
Fig.~\ref{fig:exp4} shows the performance  of Algorithm~1~(versus the optimal) and Algorithm~2 for different graphs and percentages of nodes that are helpers. The utility stays above 91\% of the optimal for all percentages of helpers. The lowest performance occurs when the percentage of helpers is  25-35\% for the BA and WS graphs. Further, the percentage of helpers does not have a significant impact on Algorithm~2. Lastly, the results show that trees always need many relays as they are sparse graphs.

\noindent \textbf{Running time.}
Table~\ref{tab:timing} reports the per-instance running times of the different algorithms. Algorithms~1~and~2 take under 42\,ms even for $n=800$, while the ILP solver requires significantly more time.
For Phase~1, the baselines are faster than Algorithm~1 at the expense of lower utilities~(as we saw in Fig.~\ref{fig:stage12-panel}). For Phase~2, Algorithm~2 has a similar runtime to Mehlhorn and both are significantly faster than SPT since SPT must compute more shortest paths between terminals.

\begin{table}[t]
\centering
\caption{Average running time per instance (ms) for each algorithm across two network sizes. For the BA instances, $m=6$, and for the WS instances, $k=8$ and $p=0.3$.}
\label{tab:timing}
\setlength{\tabcolsep}{3.52pt}
\begin{tabular}{ll rrrrrr}
 & & \multicolumn{3}{c}{$n = 200$} & \multicolumn{3}{c}{$n = 800$} \\
\cmidrule(lr){3-5}\cmidrule(lr){6-8}
 & Algorithm & BA & WS  & Tree & BA & WS & Tree \\
\midrule
\multirow{4}{*}{Phase~1}
 & NBY~(Alg.~1) &  8.89  &  7.08  &  3.06  &  41.95  &  35.24  &  13.01  \\
 & Utility Greedy               &  0.23 &  0.20 &  0.16 &   0.85 &   0.76 &  0.60 \\
 & Density Greedy              &  0.23 &  0.20 &  0.16 &   0.87 &   0.80 &  0.64 \\
 & OPT (ILP)                   & 117   & 96   & 19.80    &  264.23   &  207.50   & 24.20    \\
\midrule
\multirow{4}{*}{Phase~2}
 & GK~(Alg.~2) &  0.54 &  0.64 &  2.02 &   5.76 &   6.80 &  18.34 \\
 & Mehlhorn                    &  1.15 &  1.22 &  1.21 &   5.14 &   4.72 &  6.69 \\
 & SPT                         &  8.21 & 9.47 &  8.31 &  135.60 &  153.33 & 138.37 \\
 & OPT (ILP)                   & 567   & 6921  &  79   & 101144   & 299294 & 322 \\
\end{tabular}
\end{table}

\section{Conclusion and Future Work}
In this work, we proposed a novel framework for HFSL in decentralized environments with high resource heterogeneity. In particular, we focused on two fundamental aspects: the client-helper assignment and the aggregation. We formulated the underlying optimization problems and solved them using polynomial-time approximation algorithms. Our experiments showed that, in practice, these algorithms perform better than the approximation guarantees and outperform baselines. An interesting future direction could be to design methods for devices to make decisions on the assignment and aggregation based only on partial information on the network topology.

{
\bibliography{ref}

@article{TTIC25,
  author       = {Joana Tirana and
                  Dimitra Tsigkari and George Iosifidis and Dimitris Chatzopoulos},
  title        = {Minimization of the Training Makespan in Hybrid Federated Split Learning},
  journal      = {IEEE Trans. on Mobile Computing},
  volume       = {24},
  number       = {6},
  pages        = {5400--5417},
  year         = {2025}
}

@inproceedings{tirana2024workflow,
  title={Workflow optimization for parallel split learning},
  author={Tirana, Joana and Tsigkari, Dimitra and Iosifidis, George and Chatzopoulos, Dimitris},
  booktitle={Proc.~of IEEE INFOCOM 2024},
  pages={1331--1340},
  year={2024}
}

@inproceedings{thapa2022splitfed,
  title={Splitfed: When federated learning meets split learning},
  author={Thapa, Chandra and Arachchige, Pathum Chamikara Mahawaga and Camtepe, Seyit and Sun, Lichao},
  booktitle={Proc.~of AAAI 2022},
  volume={36},
  issue={8},
  pages={8485--8493},
  year={2022}
}

@article{vepakomma2018split,
  title={Split learning for health: Distributed deep learning without sharing raw patient data},
  author={Vepakomma, Praneeth and Gupta, Otkrist and Swedish, Tristan and Raskar, Ramesh},
  journal={arXiv preprint arXiv:1812.00564},
  year={2018}
}

@inproceedings{liu2022energy,
  title={Energy efficient user scheduling for hybrid split and federated learning in wireless {UAV} networks},
  author={Liu, Xiaolan and Deng, Yansha and Mahmoodi, Toktam},
  booktitle={Proc.~of IEEE ICC 2022},
  pages={1--6},
  year={2022}
}

@inproceedings{chang2025d2d,
  title={{D2D}-Assisted Split Learning Approach for Model-Heterogeneous Federated Learning},
  author={Chang, Ping-Chien and Chiu, Te-Chuan and Huang, Hsiang-Ting},
  booktitle={Proc.~of IEEE GLOBECOM 2025},
  pages={5653--5658},
  year={2025}
}

@article{cheng2023cheese,
  title={CHEESE: Distributed clustering-based hybrid federated split learning over edge networks},
  author={Cheng, Zhipeng and Xia, Xiaoyu and Liwang, Minghui and Fan, Xuwei and Sun, Yanglong and Wang, Xianbin and Huang, Lianfen},
  journal={IEEE Transactions on Parallel and Distributed Systems},
  volume={34},
  number={12},
  pages={3174--3191},
  year={2023},
  publisher={IEEE}
}

@article{fotouhi2024dominating,
  title={Dominating Set Model Aggregation for communication-efficient decentralized deep learning},
  author={Fotouhi, Fateme and Balu, Aditya and Jiang, Zhanhong and Esfandiari, Yasaman and Jahani, Salman and Sarkar, Soumik},
  journal={Neural Networks},
  volume={171},
  pages={25--39},
  year={2024},
  publisher={Elsevier}
}

@article{pu2016d2d,
  title={{D2D} fogging: An energy-efficient and incentive-aware task offloading framework via network-assisted {D2D} collaboration},
  author={Pu, Lingjun and Chen, Xu and Xu, Jingdong and Fu, Xiaoming},
  journal={IEEE JSAC},
  volume={34},
  number={12},
  pages={3887--3901},
  year={2016},
  publisher={IEEE}
}

@article{lera2018availability,
  title={Availability-aware service placement policy in fog computing based on graph partitions},
  author={Lera, Isaac and Guerrero, Carlos and Juiz, Carlos},
  journal={IEEE Internet of Things Journal},
  volume={6},
  number={2},
  pages={3641--3651},
  year={2018},
  publisher={IEEE}
}

@article{Nutov2006,
  author       = {Zeev Nutov and
                  Israel Beniaminy and
                  Raphael Yuster},
  title        = {A (1-1/\emph{e})-approximation algorithm for the generalized assignment
                  problem},
  journal      = {Operations Research Letters},
  volume       = {34},
  number       = {3},
  pages        = {283--288},
  year         = {2006}
}

@article{Guha1999,
  author       = {Sudipto Guha and
                  Samir Khuller},
  title        = {Improved Methods for Approximating Node Weighted Steiner Trees and Connected Dominating Sets},
  journal      = {Information and Computation},
  volume       = {150},
  number       = {1},
  pages        = {57--74},
  year         = {1999}
}

@article{beltran2023decentralized,
  title={Decentralized federated learning: Fundamentals, state of the art, frameworks, trends, and challenges},
  author={Beltr{\'a}n, Enrique Tom{\'a}s Mart{\'\i}nez and P{\'e}rez, Mario Quiles and S{\'a}nchez, Pedro Miguel S{\'a}nchez and Bernal, Sergio L{\'o}pez and Bovet, G{\'e}r{\^o}me and P{\'e}rez, Manuel Gil and P{\'e}rez, Gregorio Mart{\'\i}nez and Celdr{\'a}n, Alberto Huertas},
  journal={IEEE Communications Surveys \& Tutorials},
  volume={25},
  number={4},
  pages={2983--3013},
  year={2023},
  publisher={IEEE}
}

@inproceedings{tu2020network,
  title={Network-aware optimization of distributed learning for fog computing},
  author={Tu, Yuwei and Ruan, Yichen and Wagle, Satyavrat and Brinton, Christopher G and Joe-Wong, Carlee},
  booktitle={Proc.~of IEEE INFOCOM 2020},
  pages={2509--2518},
  year={2020}
}

@article{Mehlhorn1988,
  author    = {Mehlhorn, Kurt},
  title     = {A faster approximation algorithm for the {Steiner} problem in graphs},
  journal   = {Inf. Process. Lett.},
  volume    = {27},
  number    = {3},
  pages     = {125--128},
  year      = {1988},
  publisher = {Elsevier}
}

@inproceedings{li2024accelerating,
  title={Accelerating Wireless Distributed Learning through Hybrid Split and Federated Learning},
  author={Li, Xuefei and Guo, Kun and Wang, Xijun and Gao, Ruifeng and Yang, Howard H},
  booktitle={Proc.~of IEEE GLOBECOM 2024},
  pages={806--811},
  year={2024}
}

@inproceedings{shen2023effectively,
  title={Effectively heterogeneous federated learning: A pairing and split learning based approach},
  author={Shen, Jinglong and Wang, Xiucheng and Cheng, Nan and Ma, Longfei and Zhou, Conghao and Zhang, Yuan},
  booktitle={Proc.~of IEEE GLOBECOM 2023},
  pages={5847--5852},
  year={2023}
}

@inproceedings{pappas2021ipls,
  title={Ipls: A framework for decentralized federated learning},
  author={Pappas, Christodoulos and Chatzopoulos, Dimitris and Lalis, Spyros and Vavalis, Manolis},
  booktitle={Proc.~of IEEE IFIP Networking Conference 2021},
  pages={1--6},
  year={2021}
}

@book{GareyJ79,
  author       = {Michael R. Garey and
                  David S. Johnson},
  title        = {Computers and Intractability: {A} Guide to the Theory of NP-Completeness},
  publisher    = {W. H. Freeman},
  year         = {1979}
}

@inproceedings{ganian2026makespan,
  title={Makespan Minimization in Split Learning: From Theory to Practice},
  author={Ganian, Robert and {Mc~Inerney}, Fionn and Tsigkari, Dimitra},
  booktitle={Proc.~of IEEE INFOCOM 2026},
  pages={1--10},
  year={2026}
}

@article{KleinR95,
  author       = {Philip N. Klein and R. Ravi},
  title        = {A Nearly Best-Possible Approximation Algorithm for Node-Weighted Steiner Trees},
  journal      = {Journal of Algorithms},
  volume       = {19},
  number       = {1},
  pages        = {104--115},
  year         = {1995}
}

@inproceedings{CKLPGS22,
  author       = {Li Chen and
                  Rasmus Kyng and
                  Yang P. Liu and
                  Richard Peng and
                  Maximilian Probst Gutenberg and
                  Sushant Sachdeva},
  title        = {Maximum Flow and Minimum-Cost Flow in Almost-Linear Time},
  booktitle    = {Proc.~of {IEEE} FOCS 2022},
  pages        = {612--623},
  year         = {2022}
}

@book{BJS11,
  author       = {Mokhtar S. Bazaraa and John J. Jarvis and Hanif D. Sherali},
  title        = {Linear Programming and Network Flows},
  edition       = {Fourth},
  publisher    = {Wiley},
  year         = {2011}
}

@book{Peleg00,
  author       = {David Peleg},
  title        = {Distributed Computing: A Locality-Sensitive Approach},
  publisher    = {SIAM},
  year         = {2000}
}

@book{CLRS,
  author       = {Thomas H. Cormen and Charles E. Leiserson and Ronald L. Rivest and Clifford Stein},
  title        = {Introduction to Algorithms},
  edition       = {Fourth},
  publisher    = {The MIT Press},
  year         = {2022}
}
\bibliographystyle{ieeetr}
}

\end{document}